\documentclass[aps,prd,twocolumn,superscriptaddress,nofootinbib,floatfix]{revtex4-2}
\usepackage{amsmath,amssymb,bm}
\usepackage{graphicx}
\usepackage{booktabs}
\usepackage{dcolumn}
\usepackage{xcolor}
\usepackage[colorlinks=true,linkcolor=blue,citecolor=blue,urlcolor=blue]{hyperref}

\newcommand{\Hf}{\Lambda}
\newcommand{\rh}{r_{h}}
\newcommand{\ro}{r_{0}}
\newcommand{\dd}{\mathrm{d}}
\newcommand{\Dphi}{\Delta_{\phi}}
\newcommand{\Emax}{E_{0}^{\rm max}}

\begin{document}

\title{Distortion-driven violation of the chaos bound around electrically charged black holes}

\author{Shubham Kala}
\email{shubhamkala871@gmail.com}
\affiliation{Centre for Space Research, North-West University, Potchefstroom 2520, South Africa}

\author{Ritesh Pandey}
\email{riteshphy0@gmail.com}
\affiliation{Centre for Space Research, North-West University, Potchefstroom 2520, South Africa}

\author{Amare Abebe}
\email{Amare.Abebe@nithecs.ac.za}
\affiliation{Centre for Space Research, North-West University, Potchefstroom 2520, South Africa}
\affiliation{National Institute for Theoretical and Computational Sciences (NITheCS), South Africa}

\author{G. G. L. Nashed}
\email{nashed@bue.edu.eg}
\affiliation{Centre for Theoretical Physics, The British University in Egypt, Cairo 11837, Egypt}
\affiliation{Centre for Space Research, North-West University, Potchefstroom 2520, South Africa}

\author{Hemwati Nandan}
\email{hnandan@associates.iucaa.in}
\affiliation{Department of Physics, Hemvati Nandan Bahuguna Garhwal Central University, Srinagar, Garhwal, Uttarakhand 246174, India}
\affiliation{Centre for Space Research, North-West University, Potchefstroom 2520, South Africa}


\begin{abstract}
We investigate whether the surface gravity $\kappa$ bounds the Lyapunov exponent of charged test particles around a Harrison-charged distorted black hole, the classical particle analogue of the Maldacena--Shenker--Stanford chaos bound. We analyse equatorial equilibrium orbits and their stability under radial and polar perturbations. We show that the surface $r=\infty$ of this spacetime is regular and lies at a finite proper distance, so that the solution is a local one, and that the horizon bounds a trapped region for every admissible charge only if the distortion parameter satisfies $Bm\lesssim0.618$. Within this range we derive a closed-form Lyapunov exponent for static particles, which does not exceed $\kappa$, and a near-horizon expansion which shows that the bound is respected sufficiently close to the horizon for any fixed angular momentum. In the limit of large angular momentum the exponent approaches that of the unstable equatorial photon orbit, so that the bound is violated at a finite distance from the horizon once the distortion exceeds a critical value. This critical value decreases with increasing charge, from $Bm=0.3$ for the uncharged seed to $0.263$ near the maximal admissible charge. Equilibria close to the horizon are stable against polar perturbations, or marginally stable for static particles, whereas a field-null point created by the distortion is a saddle whose Lyapunov exponent vanishes at a critical specific charge and grows as the square root of the specific charge well above it. Because the violation persists for the uncharged seed, far from extremality, it identifies the environment of the black hole, rather than its charge or the approach to extremality, as a distinct origin of the breakdown of the bound. External distortion alone can thus drive particle dynamics beyond the limit set by the horizon temperature.
\\

\end{abstract}

\maketitle

\section{Introduction}
\label{sec:intro}

Chaotic behaviour in quantum many-body systems is diagnosed by the exponential growth of out-of-time-ordered correlators, $C(t)\sim e^{\lambda t}$, with a Lyapunov exponent $\lambda$ that measures the sensitivity to initial data \cite{Shenker:2013pqa}. Maldacena, Shenker and Stanford (MSS) argued that, for a thermal system at temperature $T$ with a large number of degrees of freedom, this exponent obeys the universal bound \cite{Maldacena:2015waa}
\begin{equation}
\lambda \le \frac{2\pi T}{\hbar},
\label{eq:MSS}
\end{equation}
which is saturated by black holes in Einstein gravity. A classical counterpart was found by Hashimoto and Tanahashi \cite{Hashimoto:2016dfz}: a particle held in unstable equilibrium close to a non-extremal horizon by an external (electromagnetic or scalar) force has a Lyapunov exponent that tends to the surface gravity $\kappa = 2\pi T$ as the equilibrium approaches the horizon. Whether $\lambda\le\kappa$ continues to hold once sub-leading near-horizon effects, angular momentum, or the geometry away from the horizon are included has since been examined for a variety of charged black holes. Zhao \textit{et al.} showed that the bound is respected by static particles around Reissner--Nordstr\"om (RN) and RN--AdS black holes but violated in several other charged geometries \cite{Zhao:2018wkl}. The angular momentum of the probe was subsequently found to enlarge the Lyapunov exponent and to produce violations in RN \cite{Lei:2021koj}, in black holes with quasitopological electromagnetism \cite{Lei:2021qmh}, and in Kerr--Newman(-AdS) black holes \cite{Kan:2021blg,Gwak:2022xje}. Gao \textit{et al.} \cite{Gao:2022ybw} computed the exponent exactly from the Jacobian of the radial phase-space flow for circular equilibria of charged particles around the charged Kiselev black hole, and found that the bound is satisfied close to the horizon but violated at a finite distance from it once the charge of the black hole and the angular momentum of the particle are sufficiently large. Recent investigations have explored the chaos bound and its possible violation in various black hole spacetimes, including Einstein–Euler–Heisenberg AdS, Kerr–Newman–Taub–NUT, Bardeen, and charged Taub–NUT black holes, as well as curved acoustic black holes and rotating Einstein–Euler–Heisenberg black holes~\cite{Chen:2022tbb,Chen:2023wph,Wang:2023khb,Tang:2023wyn,Singh:2024qfw,Fayyaz:2026qeg,Zulqarnain:2026yqo}. Further studies have examined the dependence of the chaos bound on spatial regions and the conditions under which its violation occurs \cite{Wang:2023crk}. The interpretation of such violations is under discussion. Targema \textit{et al.}\ attributed certain violations reported for the charged Kiselev black hole to an angular momentum that was not fixed consistently by the circular-orbit conditions \cite{Targema:2026mss}, and related others to the near-extremal regime, in which $\kappa$ becomes small while the exponent of an orbit outside the near-horizon throat remains finite \cite{Targema:2026geo}. We return to both points in Secs.~\ref{sec:method} and \ref{sec:conclusions}.

In this classical setting $\lambda$ is the instability exponent of an equilibrium orbit. The radial motion at fixed angular momentum is integrable, so that a positive $\lambda$ signals exponential sensitivity near a separatrix and not chaos in itself, and it is not computed from an out-of-time-ordered correlator. Following common usage we call $\lambda\le\kappa$ the chaos bound, but we understand it throughout as the classical particle analogue of Eq.~\eqref{eq:MSS}; its violation does not contradict the result of Ref.~\cite{Maldacena:2015waa}.

Astrophysical black holes are not isolated, and the influence of surrounding matter or external fields is modelled by distorted black hole solutions \cite{Geroch:1982}. Several aspects of distorted black holes have been investigated in the literature, including their internal structure, geodesic motion, shadow properties, and extensions to electrically charged and rotating spacetimes \cite{Fairhurst:2000xh,Frolov:2007xi,Abdolrahimi:2013cza,Abdolrahimi:2015rua,Shoom:2015slu,Abdolrahimi:2015gea,Grover:2018tbq}. Recently, Nashed and Capozziello \cite{Nashed:2026ecdbh} applied a Harrison transformation \cite{Harrison:1968,Ernst:1968,Stephani:2003tm} to the static distorted vacuum black hole of Ref.~\cite{Astorino:2026seed} and obtained an exact, electrically charged and distorted solution of the Einstein--Maxwell equations. Two features make this spacetime an interesting arena for the chaos bound. First, the Harrison charging leaves the location of the Killing horizon and the surface gravity unchanged in the time normalisation of the seed, so that the charge can be varied at fixed horizon radius and surface gravity. Second, the spacetime is not asymptotically flat: the external distortion modifies the equatorial geometry at large radius, including the circumferential radius of equatorial circles and the location of the photon orbit.

In this paper, we apply the Jacobian method of Ref.~\cite{Gao:2022ybw} to investigate charged particles at equatorial equilibrium orbits around a Harrison-charged distorted black hole. We first establish the admissible parameter domain, which is more restrictive than might be expected. The absence of conical singularities fixes the period of the azimuthal coordinate, while the requirement that the Harrison factor remain bounded away from zero outside the horizon imposes the charge constraint $E_0<Bm/\sqrt{1-B^2m^2}$. We also show that $r=\infty$ is a regular surface at a finite proper distance, so that the solution is interpreted as a local one, and that the horizon bounds a trapped region for every admissible charge only if $Bm\lesssim0.618$, the range to which we restrict the analysis. For static particles, we obtain an analytical expression for the Lyapunov exponent and demonstrate that it does not exceed $\kappa$ in this range. Extending the analysis to arbitrary angular momentum, we derive the leading near-horizon correction,
$\lambda^2=\kappa^2[1-2D'(\rh)(\ro-\rh)/(D(\rh)+L^2)]$, which shows that the bound is satisfied sufficiently close to the horizon for every fixed $L$, because $D'(\rh)>0$ throughout this range. In the large-angular-momentum limit, the Lyapunov exponent approaches that of the unstable equatorial photon orbit, which exceeds $\kappa$ when the distortion parameter crosses a critical value $B_\ast$. These results indicate that the external distortion plays the dominant role in the violation of the bound, while the charge acts as a secondary facilitating factor. Finally, extending the investigation beyond the radial phase space, we find that near-horizon equilibria are stable, or marginally stable for $L=0$, against polar perturbations, whereas a second family of equilibria associated with an electric-field null point generated by the distortion is always a saddle. It becomes polar-unstable above a critical specific charge $q_c$, with a Lyapunov exponent that grows as $\sqrt{q}$ for $q\gg q_c$.

The paper is organised as follows. Section~\ref{sec:spacetime} summarises the spacetime, its regularity conditions and its equatorial reduction. Section~\ref{sec:method} reviews the Jacobian method. Analytic results for static particles, the near-horizon region and the eikonal limit are derived in Sec.~\ref{sec:analytic}. Numerical results are presented in Sec.~\ref{sec:numerics}, and the polar direction and the outer equilibria are analysed in Sec.~\ref{sec:polar}. We conclude in Sec.~\ref{sec:conclusions}. Appendix~\ref{app:nh} contains the near-horizon expansion. We use $G=c=\hbar=1$, the signature $(-,+,+,+)$, and geometrised Gaussian units in which the Einstein--Maxwell equations read $G_{\mu\nu}=2\left(F_{\mu\alpha}F_{\nu}{}^{\alpha}-\tfrac14 g_{\mu\nu}F_{\alpha\beta}F^{\alpha\beta}\right)$. Numerical values are quoted in units of the seed mass parameter, $m=1$.

\section{The Harrison-charged distorted black hole}
\label{sec:spacetime}

\subsection{Metric and field equations}

The electrically charged generalisation of the static distorted black hole spacetime, obtained from the vacuum seed geometry through a Harrison transformation, is described by the following metric~\cite{Nashed:2026ecdbh}:
\begin{align}
\dd s^2 ={}& -\frac{\Sigma f}{\Hf^2}\,\dd t^2+\Hf^2\Sigma\left(\frac{\dd r^2}{f}+\frac{r^2\dd\theta^2}{P}\right) \nonumber\\
&+\Hf^2\,\frac{4r^2\sin^2\theta\,P\,\Dphi^2}{\left(1+B^2mr\cos^2\theta+\Omega_1\right)^2}\,\dd\phi^2 ,
\label{eq:metric}
\end{align}
with $\phi\in[0,2\pi)$ and
\begin{align}
\Omega_1 &= \sqrt{1+B^2r\left[r+\left(2m+B^2m^2r-r\right)\cos^2\theta\right]}, \\
f &= \left(1-\frac{2m}{r}-B^2m^2\right)\left(1+B^2r^2\right), \\
P &= 1+B^2m^2\cos^2\theta, \qquad A^2 = \Sigma f, \\
\Sigma &= \frac{\left(1+B^2mr\cos^2\theta+\Omega_1\right)^2}{4\,\Omega_1^4}, \\
\Hf &= 1-E_0^2A^2 . \label{eq:Harrison}
\end{align}
The gauge potential is $\xi_\mu\dd x^\mu=\xi_t\,\dd t$ with
\begin{equation}
\xi_t = \frac{E_0A^2}{\Hf}.
\label{eq:potential}
\end{equation}
Here $m$ is the mass parameter of the seed, which reduces to the Schwarzschild mass for $B=E_0=0$, and $A=\sqrt{\Sigma f}$ is the lapse of the seed. $\Hf$ is the Harrison factor, which carries the electric charging and equals unity for $E_0=0$. The parameter $B$, of dimension inverse length, controls the distortion and the dimensionless parameter $E_0$ the Harrison charging. For $E_0=0$ the metric reduces to the vacuum seed and for $B=0$ to the Harrison form of the RN solution \cite{Nashed:2026ecdbh}.

\subsection{Horizon, surface gravity and time normalisation}

The Killing horizon of $\partial_t$ is located at the largest root of $f$,
\begin{equation}
\rh = \frac{2m}{1-B^2m^2},\qquad B^2m^2<1,
\label{eq:rh}
\end{equation}
where $A^2=0$ and therefore $\Hf=1$ and $\xi_t=0$. The surface gravity is independent of $\theta$ and of $E_0$ \cite{Nashed:2026ecdbh},
\begin{equation}
\kappa = \frac{f'(\rh)}{2} = \frac{(1+B^2m^2)^2}{4m}.
\label{eq:kappa}
\end{equation}
Because the spacetime is not asymptotically flat, the normalisation of $\partial_t$ is a convention, and $\kappa$ in Eq.~\eqref{eq:kappa} refers to the normalisation implicit in Eq.~\eqref{eq:metric}. For $B=0$ this is not the asymptotic normalisation of RN: with $\bar t=t/(1-E_0^2)$ one recovers the usual RN surface gravity $(r_+-r_-)/(2r_+^2)=(1-E_0^2)/(4m)$, which does depend on the charge. This has no consequence for the chaos bound, because a rescaling $t\to c\,t$ multiplies both $\kappa$ and a Lyapunov exponent measured in the time $t$ by the same factor. All our statements are therefore formulated in terms of the ratio $\lambda/\kappa$, or equivalently the sign of $\lambda^2-\kappa^2$, which is independent of the normalisation.

\subsection{Regularity and the admissible parameter domain}
\label{sec:regularity}

On both semi-axes $\theta=0,\pi$ one has $\Omega_1=1+B^2mr$, so that $1+B^2mr\cos^2\theta+\Omega_1=2\Omega_1$ and $\Sigma=\Omega_1^{-2}$. The ratio of circumference to radius of small circles around the axis then equals $2\pi$ if and only if
\begin{equation}
\Dphi = \frac{1}{1+B^2m^2},
\label{eq:Dphi}
\end{equation}
independently of $E_0$, since $\Hf^2$ multiplies $g_{\theta\theta}$ and $g_{\phi\phi}$ alike. With this choice there is no conical singularity on either axis. Evaluating Gauss's law, $Q=(4\pi)^{-1}\oint\sqrt{-g}\,F^{tr}\,\dd\theta\,\dd\phi$, we find $Q=2mE_0\Dphi$ for any $B$. Hence the identification $E_0=Q(1+B^2m^2)/(2m)$ of Ref.~\cite{Nashed:2026ecdbh} holds precisely for the regular-axis value \eqref{eq:Dphi}, which we adopt throughout.

\subsubsection{Harrison factor}

The metric degenerates where $\Hf=0$. Since $\xi_t$ depends on the coordinates only through $A^2$, its gradient is
\begin{equation}
\partial_i\xi_t=\frac{E_0}{\Hf^2}\,\partial_iA^2 ,
\label{eq:dxi}
\end{equation}
and the Maxwell invariant takes the form
\begin{equation}
F_{\mu\nu}F^{\mu\nu}=-\frac{2E_0^2}{A^2\Hf^4}\,h^{ij}\,\partial_iA^2\,\partial_jA^2 ,
\label{eq:FFinv}
\end{equation}
where $h_{ij}$ is the spatial part of the seed metric. For $B=0$ one has $h^{rr}=A^2=1-2m/r$, $Q=2mE_0$ and areal radius $R=\Hf r$, and Eq.~\eqref{eq:FFinv} reduces to the RN value
\begin{equation}
F_{\mu\nu}F^{\mu\nu}\big|_{B=0}=-\frac{2Q^2}{R^4}.
\label{eq:FF_RN}
\end{equation}
Since the field is purely electric, $F_{\mu\nu}{}^{\ast}F^{\mu\nu}=0$, and the traceless Einstein--Maxwell equations give
\begin{equation}
R_{\mu\nu}R^{\mu\nu}=\left(F_{\mu\nu}F^{\mu\nu}\right)^2 .
\label{eq:RR}
\end{equation}
Both invariants therefore diverge on any surface $\Hf=0$ on which $\nabla A^2\neq0$, and such a surface is a curvature singularity.

Whether $\Hf$ can vanish is decided by the range of the seed lapse $A^2$. On the symmetry axis, $\theta=0,\pi$, where $\Omega_1=1+B^2mr$ and $\Sigma=\Omega_1^{-2}$,
\begin{equation}
A^2\big|_{\rm axis}=\frac{\left(1-B^2m^2-2m/r\right)\left(1+B^2r^2\right)}{\left(1+B^2mr\right)^2}
\;\xrightarrow[r\to\infty]{}\;\frac{1-B^2m^2}{B^2m^2},
\label{eq:A2axis}
\end{equation}
which it approaches monotonically. On the equator, by contrast,
\begin{equation}
A^2\big|_{\theta=\pi/2}\;\xrightarrow[r\to\infty]{}\;\frac{1-B^2m^2}{4}<\frac{1-B^2m^2}{B^2m^2},
\label{eq:A2equator}
\end{equation}
where the inequality follows from $B^2m^2<1$. For
\begin{equation}
Bm<\frac{\sqrt5-1}{2}\simeq0.618
\label{eq:rs_exists}
\end{equation}
this limit is reached from above, after a maximum at a finite radius $r_s$ (see Sec.~\ref{sec:static}). A numerical scan of the $(r,\theta)$ plane confirms that
\begin{equation}
\sup_{r>\rh,\;0\le\theta\le\pi}A^2=\frac{1-B^2m^2}{B^2m^2},
\label{eq:supA2}
\end{equation}
approached on the axis as $r\to\infty$. Since the supremum is not attained at any finite $r$, $\Hf>0$ at every point outside the horizon if and only if $E_0\le\Emax$, and $\Hf$ stays bounded away from zero if and only if
\begin{equation}
E_0<\Emax\equiv\frac{Bm}{\sqrt{1-B^2m^2}} .
\label{eq:E0max}
\end{equation}
With $Q=2mE_0\Dphi$ and Eq.~\eqref{eq:Dphi}, this is equivalent to
\begin{equation}
Q<Q_{\rm max}\equiv\frac{2Bm^2}{(1+B^2m^2)\sqrt{1-B^2m^2}} .
\label{eq:Qmax}
\end{equation}

The limit $B\to0$ is not uniform. At fixed $r$,
\begin{equation}
\lim_{B\to0}A^2=1-\frac{2m}{r}<1
\quad\Longrightarrow\quad
\Hf>0\ \ \text{for}\ \ E_0<1,
\label{eq:RNlimit}
\end{equation}
which is the RN condition, under which the asymptotically normalised surface gravity $(1-E_0^2)/(4m)$ stays positive, whereas
\begin{equation}
\Emax=Bm+\tfrac12B^3m^3+O(B^5m^5)\;\xrightarrow[B\to0]{}\;0 .
\label{eq:E0max_smallB}
\end{equation}
For any $B>0$, Eq.~\eqref{eq:E0max} is therefore imposed by the region $r\gtrsim1/B$ near the axis, where $A^2|_{\rm axis}$ exceeds unity and grows towards the limit in Eq.~\eqref{eq:A2axis}.

For example, the parameters $B=0.1/m$ and $Q=0.5\,m$ used in the numerical examples of Ref.~\cite{Nashed:2026ecdbh} give, with Eq.~(7) of that work,
\begin{equation}
E_0=\frac{Q\,(1+B^2m^2)}{2m}=0.2525>\Emax=0.1005 .
\label{eq:NCexample}
\end{equation}
The Harrison factor then vanishes on the symmetry axis at the root of $E_0^2A^2|_{\rm axis}=1$,
\begin{equation}
\Hf(r_\Lambda,\theta=0)=0,\qquad r_\Lambda\simeq66.6\,m,
\label{eq:rLambda}
\end{equation}
so that those examples are regular only if the solution is truncated at a smaller radius. On the equator $\Hf$ remains positive for these parameters: with $A_s^2\equiv A^2(r_s,\pi/2)\simeq0.587$,
\begin{equation}
\min_{r>\rh}\Hf\big|_{\theta=\pi/2}=1-E_0^2A_s^2\simeq0.963 .
\label{eq:Lambda_eq_min}
\end{equation}

\subsubsection{Absence of an asymptotic region}

The region $r\to\infty$ is not an asymptotic one. In terms of $x=1/r$ all metric functions in Eq.~\eqref{eq:metric} are analytic at $x=0$. On the equator, for example,
\begin{equation}
A^2=\frac{(x+s)^2(1-B^2m^2-2mx)}{4s^2},\quad s\equiv\sqrt{x^2+B^2},
\label{eq:A2x}
\end{equation}
and $g_{xx}$, $g_{\theta\theta}$ and $g_{\phi\phi}$ are finite and non-zero there. The surface $r=\infty$ therefore lies at a finite proper distance from the horizon: for the seed with $Bm=0.3$ this distance is $4.36m$ along the equator and $7.80m$ along the axis. Null rays reach it in a finite time $t$. It is also regular, in line with the finite curvature noted in Ref.~\cite{Astorino:2026seed}: for the same seed the Kretschmann scalar on the equator rises from $0.59\,m^{-4}$ at $r=5m$ to $7.41\,m^{-4}$ at $r=\infty$. The metric can thus be continued to $x<0$, where we have verified that the field equations continue to hold. On the axis of the continuation $A^2=(1-B^2m^2-2mx)(x^2+B^2)/(x+B^2m)^2$ diverges as $x\to-B^2m$, so that for any $E_0\neq0$ a singularity $\Hf=0$ is met beyond $r=\infty$.

We therefore regard the solution as a local one, valid for $\rh\le r<r_{\rm max}$ and sustained by sources at or beyond $r_{\rm max}$, as is usual for distorted black holes \cite{Geroch:1982}. The value of $r_{\rm max}$ does not enter our results as long as it exceeds the radii of the orbits considered. Equation~\eqref{eq:E0max} is then the condition that $\Hf$ stays bounded away from zero however large $r_{\rm max}$ is chosen; for a given finite $r_{\rm max}$ a larger charge would be admissible. We adopt this conservative choice and parametrise the charge by
\begin{equation}
\varepsilon\equiv E_0/\Emax\in[0,1).
\label{eq:eps}
\end{equation}

\subsubsection{Nature of the horizon}

The expansion of the outgoing null normal vanishes on the Killing horizon. Whether the horizon bounds a trapped region is then decided by the ingoing expansion, that is, by the sign of the outward derivative of the area element. From Eq.~\eqref{eq:metric} we find
\begin{align}
\partial_r\ln\sqrt{g_{\theta\theta}g_{\phi\phi}}\,\Big|_{\rh}={}&\frac{(1-B^2m^2)^2}{m(1+B^2m^2)^2}\Big[1-B^2m^2+2y\nonumber\\
&-E_0^2(1+y)^2\Big],
\label{eq:area}
\end{align}
where $y\equiv B^2m^2\cos^2\theta$. This is positive at every $\theta$ if and only if $E_0^2<1-B^2m^2$, the condition at the equator, and the horizon is then a future outer trapping horizon in the sense of Ref.~\cite{Hayward:1993wb}. For $B=0$ the condition reduces to $E_0<1$, beyond which $r=2m$ is the inner horizon of RN. For $E_0^2>1/(1+B^2m^2)$ the derivative is negative at every $\theta$, and the surface $r=\rh$ likewise has the character of an inner horizon. Within the domain \eqref{eq:E0max} the condition $E_0^2<1-B^2m^2$ holds for every $\varepsilon\in[0,1)$ if and only if $B^2m^2+Bm\le1$, that is
\begin{equation}
Bm\le\frac{\sqrt5-1}{2}\simeq0.618 .
\label{eq:Bmax}
\end{equation}
We restrict the analysis to this range. The equatorial photon orbit and the field-null point of Sec.~\ref{sec:static} then also lie at finite $r$, with $r_s\to\infty$ as $Bm$ tends to its upper limit.

\subsection{Equatorial reduction}

The metric depends on $\theta$ only through $\cos^2\theta$, so the equatorial plane is totally geodesic and charged particles with $\dot\theta=0$ at $\theta=\pi/2$ remain on it. There $\Omega_1=\Omega\equiv\sqrt{1+B^2r^2}$, $P=1$, and the metric induced on the $(t,r,\phi)$ hypersurface takes the form $\dd s^2=-F\dd t^2+N^{-1}\dd r^2+D\,\dd\phi^2$ with
\begin{align}
F &= \frac{A^2}{\Hf^2},\qquad N=\frac{f}{\Hf^2\Sigma},\qquad D=\frac{4r^2\Hf^2\Dphi^2}{(1+\Omega)^2}, \label{eq:FND}\\
\Sigma &= \frac{(1+\Omega)^2}{4\Omega^4},\qquad A^2=\Sigma f,\qquad \xi_t=\frac{E_0A^2}{\Hf}. \label{eq:eqfun}
\end{align}
Three properties will be important. First, $N/F=\Sigma^{-2}$ is regular at the horizon. Second, the circumferential radius $\sqrt{D}$ of equatorial circles tends to the finite value $2\Hf\Dphi/B$ as $r\to\infty$, as expected from the regularity of that surface, a feature of the external field that changes the large-$L$ dynamics. Third, the equatorial seed lapse behaves as $A^2=(1-B^2m^2)/4+\big[(1-B^2m^2)/B-m\big]/(2r)+O(r^{-2})$, so that for $Bm<(\sqrt5-1)/2$, the same limit as in Eq.~\eqref{eq:Bmax}, it approaches its limiting value from above and has a maximum at a finite radius $r_s$, whose role is discussed in Sec.~\ref{sec:static}. At the horizon,
\begin{align}
D(\rh)&=\frac{4m^2}{(1+B^2m^2)^2},\nonumber\\
\frac{D'(\rh)}{D(\rh)}&=\frac{(1-B^2m^2)^2\left(1+B^2m^2-E_0^2\right)}{m\,(1+B^2m^2)^2},
\label{eq:Dh}
\end{align}
where we used $\Omega(\rh)=(1+B^2m^2)/(1-B^2m^2)$ and $\Sigma(\rh)f'(\rh)=(1-B^2m^2)^2/[2m(1+B^2m^2)^2]$.

\section{Lyapunov exponent from the radial phase space}
\label{sec:method}

The motion of a unit mass particle with specific charge $q$ is described by the following Lagrangian:
\begin{equation}
\mathcal{L}=\tfrac12 g_{\mu\nu}\dot x^\mu\dot x^\nu+q\,\xi_\mu\dot x^\mu ,
\label{eq:lagr}
\end{equation}
with the sign convention of Ref.~\cite{Nashed:2026ecdbh}; with this convention $qE_0>0$ (equivalently $qQ>0$) corresponds to electric repulsion, as one checks in the RN limit. On the equator the conserved energy and angular momentum are $E=-\pi_t=F\dot t-q\xi_t$ and $L=\pi_\phi=D\dot\phi$, and $\pi_r=\dot r/N$. Solving the normalisation $g_{\mu\nu}\dot x^\mu\dot x^\nu=-1$ for $E$ gives the Hamiltonian that generates evolution in the coordinate time $t$,
\begin{equation}
E(r,\pi_r)=\sqrt{F\left(1+N\pi_r^2+\frac{L^2}{D}\right)}-q\,\xi_t ,
\label{eq:Ham}
\end{equation}
so that $\mathcal{F}_1\equiv\dd r/\dd t=\partial E/\partial\pi_r$ and $\mathcal{F}_2\equiv\dd\pi_r/\dd t=-\partial E/\partial r$. These coincide with Eqs.~(7) and (9) of Ref.~\cite{Gao:2022ybw} after the replacement $A_t\to-\xi_t$, which accounts for the opposite sign of the coupling term.

Equilibrium orbits, i.e.\ circular orbits at fixed $L$, satisfy $\pi_r=0$ and $\mathcal{F}_2=0$, that is $V'(\ro)=0$ for the effective potential
\begin{equation}
V(r)=\sqrt{X}-q\,\xi_t,\qquad X\equiv F\left(1+\frac{L^2}{D}\right).
\label{eq:V}
\end{equation}
At such a point the diagonal elements of the Jacobian $K_{ij}=\partial\mathcal{F}_i/\partial x_j$, $x=(r,\pi_r)$, vanish and its eigenvalues are $\pm\lambda$ with $\lambda^2=K_{12}K_{21}$,
\begin{align}
\lambda^2 &= -\frac{FN}{\sqrt{X}}\,V''(\ro) \label{eq:lambda}\\
&= \frac{N X'^2}{4F G^2}-\frac{N X''}{2G}+\frac{q\,\xi_t''FN}{\sqrt{X}}, \qquad G\equiv1+\frac{L^2}{D},\nonumber
\end{align}
which is Eq.~(11) of Ref.~\cite{Gao:2022ybw} with $A_t\to-\xi_t$ (we checked the identity symbolically). The equilibrium is unstable, and $\lambda$ real, when $V''(\ro)<0$. The force balance $V'(\ro)=0$ fixes $q=(\sqrt X)'/\xi_t'$ at a given radius; we follow Ref.~\cite{Gao:2022ybw} and fix $q$ while varying $L$, so that the equilibrium radius changes with $L$. The radius is obtained anew from $V'(\ro)=0$ at every $L$, so that $(\ro,L,q)$ always satisfy the equilibrium conditions, as required by the consistency argument of Ref.~\cite{Targema:2026mss}. Unless stated otherwise $q=15$, the value used in Ref.~\cite{Gao:2022ybw}.

\section{Analytic results}
\label{sec:analytic}

\subsection{Static particles}
\label{sec:static}

For $L=0$ one has $X=F$, and Eqs.~\eqref{eq:FND} - \eqref{eq:eqfun} show that the effective potential depends on $r$ only through the seed lapse $A$,
\begin{align}
V&=\mathcal{V}(A),\qquad \mathcal{V}(u)=\frac{u\,(1-qE_0u)}{1-E_0^2u^2},\nonumber\\
\mathcal{V}'(u)&=\frac{1-2qE_0u+E_0^2u^2}{(1-E_0^2u^2)^2}.
\label{eq:Vstatic}
\end{align}
Since $V'=\mathcal{V}'(A)\,\partial_rA$, there are two families of static equilibria.

\emph{(a) Coulomb-supported equilibria}, $\mathcal{V}'(A)=0$. The root compatible with $\Hf>0$ is
\begin{equation}
E_0A(\ro)=\beta_q\equiv q-\sqrt{q^2-1},\qquad q\ge1 ,
\label{eq:betaq}
\end{equation}
so the equilibrium radius depends on $q$ and $E_0$ only through $\beta_q/E_0$, and $\Hf(\ro)=1-\beta_q^2$ depends on $q$ alone. Using $\mathcal{V}''=-2E_0\sqrt{q^2-1}/\Hf^2$ at the root, $N\sqrt F=A^3/(\Hf^3\Sigma^2)$ and the identity $1-\beta_q^2=2\beta_q\sqrt{q^2-1}$, Eq.~\eqref{eq:lambda} collapses to
\begin{equation}
\lambda=\frac{\partial_r(A^2)}{2\,\Sigma\,\Hf^2}\bigg|_{\ro}
=\frac{\mathcal{K}(\ro)}{(1-\beta_q^2)^2},
\label{eq:lambda_static}
\end{equation}
where
\begin{equation}
\mathcal{K}(r)\equiv\frac{\partial_rA}{\sqrt{g^{(0)}_{rr}}}=\frac{\partial_r(A^2)}{2\Sigma}.
\end{equation}
Here $\mathcal{K}$ is the redshifted acceleration of static observers in the seed, with $\mathcal{K}(\rh)=\kappa$. As $\ro\to\rh$ (i.e.\ $q\to\infty$, $\beta_q\to0$) one recovers $\lambda\to\kappa$ \cite{Hashimoto:2016dfz}. For $B=0$, $\mathcal{K}=m/r^2$ and the areal radius is $R=\Hf r$, so that Eq.~\eqref{eq:lambda_static} gives $\lambda/\kappa=(r_+/R_0)^2<1$ with $r_+=2m$, in agreement with the result that static particles respect the bound in RN \cite{Zhao:2018wkl}.

\begin{figure}[t]
\includegraphics[width=\columnwidth]{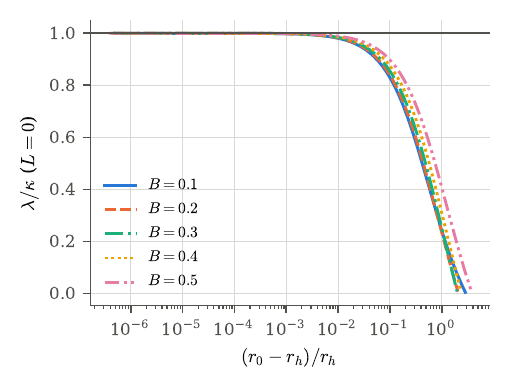}
\caption{Lyapunov exponent of static ($L=0$) Coulomb-supported particles, Eq.~\eqref{eq:lambda_static}, as a function of the distance of the equilibrium from the horizon, for $\varepsilon=0.5$ ($m=1$). Each curve ends at the field-null point $r_s$, where $\partial_r(A^2)=0$.}
\label{fig:static}
\end{figure}

For $B>0$ we evaluated Eq.~\eqref{eq:lambda_static} along the whole branch, $\rh<\ro<r_s$, for $Bm\in[0.05,0.618)$ and $\varepsilon\in[0.1,0.99]$. In every case $\lambda/\kappa$ decreases monotonically from unity, and its slope at the horizon agrees with the prediction $-D'(\rh)/D(\rh)$ of Sec.~\ref{sec:nh} to $10^{-7}$. Static Coulomb-supported particles therefore do not violate the bound in the range \eqref{eq:Bmax} (Fig.~\ref{fig:static}).

\emph{(b) The field-null point}, $\partial_rA=0$. On the equator $A^2$ has a maximum at a radius $r_s$ determined by the seed alone. Because $\partial_r\xi_t\propto\partial_r(A^2)$, both the gravitational pull and the electric field vanish there, and a particle with any $q$, including a neutral one, is in equilibrium. This family exists only because of the distortion and is studied in Sec.~\ref{sec:polar}.

\subsection{Near-horizon expansion for arbitrary angular momentum}
\label{sec:nh}

Let $\delta=\ro-\rh\to0^+$, which requires $q\to\infty$ at fixed $L$. Expanding Eq.~\eqref{eq:lambda} for a general static metric with $F$ and $N$ vanishing linearly at the horizon (Appendix~\ref{app:nh}) gives
\begin{equation}
\frac{\lambda^2}{\kappa^2}=1+\left[\frac{N_2}{N_1}-\frac{F_2}{F_1}-\frac{2G_1}{G_0}+\frac{4\xi_2}{\xi_1}\right]\delta+O(\delta^2),
\label{eq:nh_general}
\end{equation}
where $F=F_1\delta+F_2\delta^2+\dots$, and similarly for $N$, $G=1+L^2/D$ and $\xi_t$. For the charged distorted black hole the bracket simplifies remarkably: using $N/F=\Sigma^{-2}$, $\xi_t=E_0A^2+E_0^3A^4+O(A^6)$ and the explicit form of $f$, $\Sigma$ and $D$, all terms combine into
\begin{equation}
\frac{\lambda^2}{\kappa^2}=1-\frac{2D'(\rh)}{D(\rh)+L^2}\,(\ro-\rh)+O\big((\ro-\rh)^2\big),
\label{eq:nh}
\end{equation}
with $D(\rh)$ and $D'(\rh)$ given in Eq.~\eqref{eq:Dh}. Equation~\eqref{eq:nh} has the same form as for RN or Kiselev, where $D=r^2$ and the coefficient reduces to $-4\rh/(\rh^2+L^2)$. Since $D'(\rh)>0$ whenever $E_0^2<1+B^2m^2$, which is weaker than the condition $E_0^2<1-B^2m^2$ for the horizon to bound a trapped region, the bound is respected sufficiently close to the horizon for every fixed $L$ throughout the range \eqref{eq:Bmax}. The coefficient in Eq.~\eqref{eq:nh} formally changes sign for $Bm>0.786$ in the window $\sqrt{1+B^2m^2}<E_0<\Emax$. We do not interpret this as a violation of the bound by a black hole: the window lies entirely within $E_0^2>1/(1+B^2m^2)$, where, by Eq.~\eqref{eq:area}, the area element decreases outwards at every $\theta$ and $r=\rh$ has the character of an inner horizon. The first-order correction is suppressed as $L\to\infty$, so the approach to the bound becomes marginal for large angular momentum, as in RN \cite{Lei:2021koj}. The radial distance itself scales as $\ro-\rh\simeq F_1(1+L^2/D(\rh))/(4q^2\xi_1^2)$.

\subsection{Eikonal limit and the photon orbit}
\label{sec:eikonal}

For $L\to\infty$ at fixed $q$, $V'=L\,(\sqrt{F/D})'+O(L^{-1})-q\,\xi_t'$, so the equilibrium approaches a zero of $(F/D)'$, i.e.\ the unstable circular photon orbit $r_{\rm ph}$ in the equatorial plane, with $\ro-r_{\rm ph}=O(q/L)$. In Eq.~\eqref{eq:lambda} the $q$-dependent term is $O(L^{-1})$ and
\begin{equation}
\lim_{L\to\infty}\lambda^2=\lambda_{\rm ph}^2\equiv-\frac{FN\,\big(\sqrt{F/D}\big)''}{\sqrt{F/D}}\bigg|_{r_{\rm ph}},
\label{eq:lambda_ph}
\end{equation}
which is the Lyapunov exponent of the circular null geodesic in the coordinate time $t$ \cite{Cardoso:2008bp}. It depends on $B$ and $E_0$ but not on $q$. Two consequences follow. First, whenever $\lambda_{\rm ph}>\kappa$ the bound is necessarily violated for all sufficiently large $L$, whatever the specific charge of the particle. Second, through the eikonal correspondence $\omega\simeq\ell\,\Omega_{\rm ph}-i(n+\tfrac12)\lambda_{\rm ph}$ \cite{Cardoso:2008bp}, the condition $\lambda_{\rm ph}\le\kappa$ is the statement that the fundamental eikonal mode obeys $|{\rm Im}\,\omega|\le\pi T$. This has the form of Hod's bound on relaxation times \cite{Hod:2006jw}. The latter, however, concerns the least damped mode of the complete spectrum, so that $\lambda_{\rm ph}>\kappa$ does not by itself violate it. The same photon orbit fixes the equatorial shadow discussed in Ref.~\cite{Nashed:2026ecdbh}. In the present non-separable geometry this correspondence should be understood as applying to equatorial, high-$\ell$ perturbations. Moreover, since $r=\infty$ is not an asymptotic region, the quasinormal spectrum depends on the boundary condition imposed at $r_{\rm max}$, and the correspondence is to be read as a statement about the decay of wave packets localised near the photon orbit.

\section{Numerical results}
\label{sec:numerics}

We now solve $V'(\ro)=0$ and evaluate Eq.~\eqref{eq:lambda} numerically for $q=15$ and $0\le L\le100$, as in Ref.~\cite{Gao:2022ybw}, for $Bm\in\{0.1,0.2,0.3,0.4,0.5\}$ and charge fractions $\varepsilon\in\{0.25,0.5,0.75,0.95\}$. Equilibria are bracketed on a grid uniform in $\ln(r-\rh)$ and refined by Brent's method; the inner branch, i.e.\ the equilibrium closest to the horizon, varies continuously with $L$ in all cases. For $\varepsilon=0.25$ and $Bm=0.1$ and $0.2$, however, $q=15$ lies below the critical charge of Eq.~\eqref{eq:qc}, $q_c=25.99$ and $15.09$ respectively, so that the static end of this branch is the field-null point of Sec.~\ref{sec:static}, at $\ro=7.956$ and $6.468$, and not a Coulomb-supported equilibrium. The implementation was validated against the closed form \eqref{eq:lambda_static} and the expansion \eqref{eq:nh} (Table~\ref{tab:nhcheck}).

\subsection{Equilibrium orbits}

Tables~\ref{tab:r0_eps050} and \ref{tab:r0_eps095} list the radius of the inner equilibrium orbit for $L\le20$, in the format of Tables~1 - 4 of Ref.~\cite{Gao:2022ybw}, together with $\lambda^2/\kappa^2$. Increasing the distortion moves both the horizon and the equilibrium outwards, while increasing the charge moves the static equilibrium towards the horizon, because a stronger Coulomb force balances gravity closer to it. For sufficiently large $L$ the orbit moves outwards and approaches the photon orbit $r_{\rm ph}$, as anticipated in Sec.~\ref{sec:eikonal}. For $B=0.1$ and $\varepsilon=0.5$ the static equilibrium lies at $\ro=3.862$, well outside the photon orbit, and it first moves inwards to $\ro=2.844$ at $L=5$ before moving out again, because outside the photon orbit the angular-momentum term in $V'$ acts outwards and reduces the Coulomb force required for balance.

\begin{table*}[t]
\caption{Radius $r_0$ of the inner equilibrium orbit and $\lambda^2/\kappa^2$ (in brackets) as functions of the angular momentum $L$, for $q=15$, $m=1$ and $\varepsilon=0.50$. Entries with $\lambda^2/\kappa^2>1$ violate the bound.}
\label{tab:r0_eps050}
\begin{ruledtabular}
\begin{tabular}{cccccccccc}
$B$ & $Q$ & $r_h$ & $L=0$ & $L=1$ & $L=2$ & $L=3$ & $L=5$ & $L=10$ & $L=20$ \\
\hline
0.1 & 0.0995 & 2.020202 & \begin{tabular}[c]{@{}c@{}}3.862169\\ (0.0719)\end{tabular} & \begin{tabular}[c]{@{}c@{}}3.370361\\ (0.1486)\end{tabular} & \begin{tabular}[c]{@{}c@{}}2.998631\\ (0.3125)\end{tabular} & \begin{tabular}[c]{@{}c@{}}2.882253\\ (0.4450)\end{tabular} & \begin{tabular}[c]{@{}c@{}}2.843683\\ (0.5771)\end{tabular} & \begin{tabular}[c]{@{}c@{}}2.882527\\ (0.6549)\end{tabular} & \begin{tabular}[c]{@{}c@{}}2.939287\\ (0.6680)\end{tabular} \\
0.2 & 0.1963 & 2.083333 & \begin{tabular}[c]{@{}c@{}}2.375437\\ (0.6168)\end{tabular} & \begin{tabular}[c]{@{}c@{}}2.407548\\ (0.6411)\end{tabular} & \begin{tabular}[c]{@{}c@{}}2.477552\\ (0.6863)\end{tabular} & \begin{tabular}[c]{@{}c@{}}2.551814\\ (0.7239)\end{tabular} & \begin{tabular}[c]{@{}c@{}}2.673455\\ (0.7669)\end{tabular} & \begin{tabular}[c]{@{}c@{}}2.845135\\ (0.7986)\end{tabular} & \begin{tabular}[c]{@{}c@{}}2.978362\\ (0.8076)\end{tabular} \\
0.3 & 0.2885 & 2.197802 & \begin{tabular}[c]{@{}c@{}}2.337715\\ (0.8167)\end{tabular} & \begin{tabular}[c]{@{}c@{}}2.368282\\ (0.8235)\end{tabular} & \begin{tabular}[c]{@{}c@{}}2.443227\\ (0.8376)\end{tabular} & \begin{tabular}[c]{@{}c@{}}2.533771\\ (0.8517)\end{tabular} & \begin{tabular}[c]{@{}c@{}}2.700985\\ (0.8745)\end{tabular} & \begin{tabular}[c]{@{}c@{}}2.959241\\ (0.9144)\end{tabular} & \begin{tabular}[c]{@{}c@{}}3.162631\\ (0.9567)\end{tabular} \\
0.4 & 0.3762 & 2.380952 & \begin{tabular}[c]{@{}c@{}}2.475144\\ (0.8974)\end{tabular} & \begin{tabular}[c]{@{}c@{}}2.502533\\ (0.9000)\end{tabular} & \begin{tabular}[c]{@{}c@{}}2.575101\\ (0.9063)\end{tabular} & \begin{tabular}[c]{@{}c@{}}2.672599\\ (0.9148)\end{tabular} & \begin{tabular}[c]{@{}c@{}}2.877967\\ (0.9371)\end{tabular} & \begin{tabular}[c]{@{}c@{}}3.241970\\ (\textbf{1.0079})\end{tabular} & \begin{tabular}[c]{@{}c@{}}3.545604\\ (\textbf{1.1071})\end{tabular} \\
0.5 & 0.4619 & 2.666667 & \begin{tabular}[c]{@{}c@{}}2.744124\\ (0.9377)\end{tabular} & \begin{tabular}[c]{@{}c@{}}2.772230\\ (0.9389)\end{tabular} & \begin{tabular}[c]{@{}c@{}}2.850348\\ (0.9426)\end{tabular} & \begin{tabular}[c]{@{}c@{}}2.963426\\ (0.9495)\end{tabular} & \begin{tabular}[c]{@{}c@{}}3.229987\\ (0.9760)\end{tabular} & \begin{tabular}[c]{@{}c@{}}3.777173\\ (\textbf{1.0871})\end{tabular} & \begin{tabular}[c]{@{}c@{}}4.273163\\ (\textbf{1.2590})\end{tabular} \\
\end{tabular}
\end{ruledtabular}
\end{table*}
\begin{table*}[t]
\caption{Radius $r_0$ of the inner equilibrium orbit and $\lambda^2/\kappa^2$ (in brackets) as functions of the angular momentum $L$, for $q=15$, $m=1$ and $\varepsilon=0.95$. Entries with $\lambda^2/\kappa^2>1$ violate the bound.}
\label{tab:r0_eps095}
\begin{ruledtabular}
\begin{tabular}{cccccccccc}
$B$ & $Q$ & $r_h$ & $L=0$ & $L=1$ & $L=2$ & $L=3$ & $L=5$ & $L=10$ & $L=20$ \\
\hline
0.1 & 0.1891 & 2.020202 & \begin{tabular}[c]{@{}c@{}}2.313100\\ (0.5901)\end{tabular} & \begin{tabular}[c]{@{}c@{}}2.339469\\ (0.6143)\end{tabular} & \begin{tabular}[c]{@{}c@{}}2.397835\\ (0.6576)\end{tabular} & \begin{tabular}[c]{@{}c@{}}2.461027\\ (0.6907)\end{tabular} & \begin{tabular}[c]{@{}c@{}}2.567435\\ (0.7207)\end{tabular} & \begin{tabular}[c]{@{}c@{}}2.724569\\ (0.7235)\end{tabular} & \begin{tabular}[c]{@{}c@{}}2.853445\\ (0.7030)\end{tabular} \\
0.2 & 0.3729 & 2.083333 & \begin{tabular}[c]{@{}c@{}}2.155613\\ (0.8855)\end{tabular} & \begin{tabular}[c]{@{}c@{}}2.171847\\ (0.8878)\end{tabular} & \begin{tabular}[c]{@{}c@{}}2.214716\\ (0.8922)\end{tabular} & \begin{tabular}[c]{@{}c@{}}2.272220\\ (0.8946)\end{tabular} & \begin{tabular}[c]{@{}c@{}}2.394696\\ (0.8907)\end{tabular} & \begin{tabular}[c]{@{}c@{}}2.626583\\ (0.8681)\end{tabular} & \begin{tabular}[c]{@{}c@{}}2.848091\\ (0.8460)\end{tabular} \\
0.3 & 0.5482 & 2.197802 & \begin{tabular}[c]{@{}c@{}}2.234365\\ (0.9506)\end{tabular} & \begin{tabular}[c]{@{}c@{}}2.244497\\ (0.9511)\end{tabular} & \begin{tabular}[c]{@{}c@{}}2.273167\\ (0.9522)\end{tabular} & \begin{tabular}[c]{@{}c@{}}2.316043\\ (0.9533)\end{tabular} & \begin{tabular}[c]{@{}c@{}}2.424328\\ (0.9537)\end{tabular} & \begin{tabular}[c]{@{}c@{}}2.688780\\ (0.9553)\end{tabular} & \begin{tabular}[c]{@{}c@{}}2.995577\\ (0.9816)\end{tabular} \\
0.4 & 0.7149 & 2.380952 & \begin{tabular}[c]{@{}c@{}}2.406025\\ (0.9744)\end{tabular} & \begin{tabular}[c]{@{}c@{}}2.414213\\ (0.9746)\end{tabular} & \begin{tabular}[c]{@{}c@{}}2.438079\\ (0.9751)\end{tabular} & \begin{tabular}[c]{@{}c@{}}2.475687\\ (0.9761)\end{tabular} & \begin{tabular}[c]{@{}c@{}}2.580818\\ (0.9804)\end{tabular} & \begin{tabular}[c]{@{}c@{}}2.894461\\ (\textbf{1.0114})\end{tabular} & \begin{tabular}[c]{@{}c@{}}3.330806\\ (\textbf{1.1190})\end{tabular} \\
0.5 & 0.8776 & 2.666667 & \begin{tabular}[c]{@{}c@{}}2.687469\\ (0.9859)\end{tabular} & \begin{tabular}[c]{@{}c@{}}2.695510\\ (0.9860)\end{tabular} & \begin{tabular}[c]{@{}c@{}}2.719343\\ (0.9863)\end{tabular} & \begin{tabular}[c]{@{}c@{}}2.758112\\ (0.9873)\end{tabular} & \begin{tabular}[c]{@{}c@{}}2.874397\\ (0.9935)\end{tabular} & \begin{tabular}[c]{@{}c@{}}3.287499\\ (\textbf{1.0532})\end{tabular} & \begin{tabular}[c]{@{}c@{}}3.979757\\ (\textbf{1.2780})\end{tabular} \\
\end{tabular}
\end{ruledtabular}
\end{table*}

\subsection{Lyapunov exponent as a function of angular momentum}
\label{sec:Ldep}

\begin{figure}[t]
\includegraphics[width=\columnwidth]{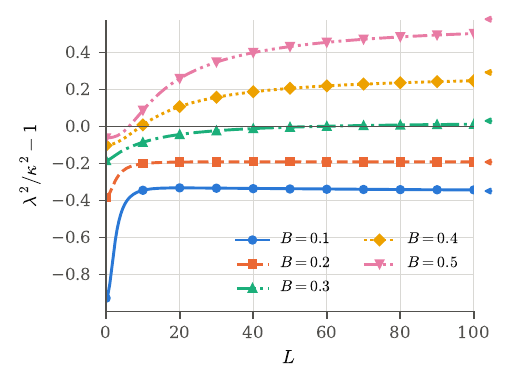}
\caption{$\lambda^2/\kappa^2-1$ along the inner branch as a function of $L$ for $q=15$, $\varepsilon=0.5$ and several values of the distortion parameter ($m=1$). Positive values violate the bound. The arrows on the right mark the eikonal limit $\lambda_{\rm ph}^2/\kappa^2-1$ of each curve, Eq.~\eqref{eq:lambda_ph}.}
\label{fig:varyB}
\end{figure}

\begin{figure*}[t]
\includegraphics[width=0.95\textwidth]{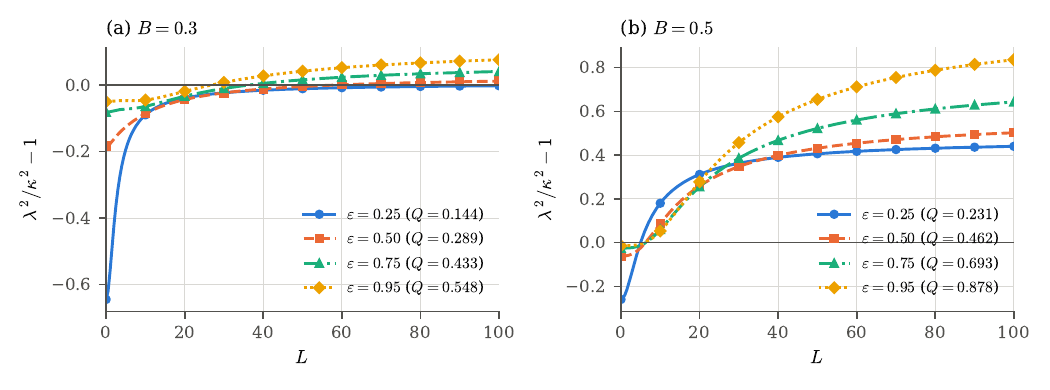}
\caption{$\lambda^2/\kappa^2-1$ along the inner branch as a function of $L$ for $q=15$ and several charge fractions $\varepsilon=E_0/E_0^{\rm max}$, for (a) $B=0.3$ and (b) $B=0.5$ ($m=1$). The physical charge $Q=2mE_0\Delta_\phi$ is given in the legend.}
\label{fig:varyeps}
\end{figure*}

\begin{table}[t]
\caption{Onset $L_c$ of the violation $\lambda>\kappa$ along the inner branch for $q=15$ (violation for $L>L_c$), together with the radius and Lyapunov exponent of the unstable equatorial photon orbit, which give the $L\to\infty$ limit. A dash means that $\lambda<\kappa$ throughout $0\le L\le100$ and $\lambda_{\rm ph}<\kappa$; a scan up to $L=3000$ finds no violation at larger $L$ either (see text). $L_c$ values above $100$ lie outside the range shown in the figures.}
\label{tab:onset}
\begin{ruledtabular}
\begin{tabular}{cccccc}
$B$ & $\varepsilon$ & $Q$ & $r_{\rm ph}$ & $\lambda_{\rm ph}/\kappa$ & $L_c$ \\
\hline
0.1 & 0.50 & 0.0995 & 3.0353 & 0.8066 & -- \\
0.2 & 0.50 & 0.1963 & 3.1613 & 0.8986 & -- \\
0.3 & 0.50 & 0.2885 & 3.4294 & 1.0149 & 57.36 \\
0.4 & 0.50 & 0.3762 & 3.9364 & 1.1366 & 9.42 \\
0.5 & 0.50 & 0.4619 & 4.9200 & 1.2567 & 6.23 \\
0.1 & 0.95 & 0.1891 & 3.0435 & 0.8085 & -- \\
0.2 & 0.95 & 0.3729 & 3.1908 & 0.9124 & -- \\
0.3 & 0.95 & 0.5482 & 3.4932 & 1.0583 & 26.55 \\
0.4 & 0.95 & 0.7149 & 4.0636 & 1.2313 & 8.65 \\
0.5 & 0.95 & 0.8776 & 5.2035 & 1.4297 & 6.02 \\
0.3 & 0.25 & 0.1443 & 3.4117 & 1.0034 & 124.65 \\
0.3 & 0.75 & 0.4328 & 3.4596 & 1.0349 & 35.99 \\
0.5 & 0.25 & 0.2309 & 4.8431 & 1.2146 & 4.97 \\
0.5 & 0.75 & 0.6928 & 5.0528 & 1.3342 & 6.29 \\
\end{tabular}
\end{ruledtabular}
\end{table}

Figs.~\ref{fig:varyB} and \ref{fig:varyeps} show $\lambda^2/\kappa^2-1$ along the inner branch, with the onset $L_c$ of the violation listed in Table~\ref{tab:onset}. At $L=0$, the bound is always satisfied, in agreement with the results of Sec.~\ref{sec:static} (at the field-null points of the two cases with $q<q_c$ noted above, $\lambda^2/\kappa^2=0.0598$ and $0.0026$). Furthermore, close to the horizon, $\lambda$ approaches $\kappa$ from below, as predicted by Eq.~\eqref{eq:nh}. For $Bm=0.1$ and $0.2$, the bound remains respected for all values of $L$ and $\varepsilon\leq0.95$. The maximum values attained are $\lambda^2/\kappa^2=0.727$ for $B=0.1$, $\varepsilon=0.95$, at $L\simeq7.5$, and $0.895$ for $B=0.2$, $\varepsilon=0.95$, at $L\simeq3.5$. In both cases, the curves overshoot their respective asymptotic values $\lambda_{\rm ph}^2/\kappa^2$ at intermediate $L$, while remaining below unity. Because of this overshoot, $\lambda_{\rm ph}<\kappa$ does not by itself exclude a violation at larger $L$. A separate scan over equilibria with $q>1$ and $L\le3000$ at these two distortions finds $\lambda<\kappa$ throughout.

For $Bm\geq0.3$ and $q=15$, the bound is violated for $L>L_c$. In all cases examined, the violation region extends over a half-line. This behaviour is consistent with the approach of $\lambda$ towards its eikonal limit, $\lambda_{\rm ph}>\kappa$, from below at large $L$. For $\varepsilon=0.5$, the onset decreases rapidly with increasing distortion, from $L_c=57.36$ at $B=0.3$ to $9.42$ at $B=0.4$ and $6.23$ at $B=0.5$. The largest violation within the plotted range occurs for $B=0.5$ and $\varepsilon=0.95$ at $L=100$, where $\lambda^2/\kappa^2=1.836$.

In the range \eqref{eq:Bmax} the charge facilitates the violation but does not independently trigger it. At $B=0.3$, the onset decreases monotonically with increasing charge, taking the values $L_c=124.65$, $57.36$, $35.99$, and $26.55$ for $\varepsilon=0.25$, $0.5$, $0.75$, and $0.95$, respectively. However, at $B=0.5$, the onset becomes nearly insensitive to the charge and exhibits a mild non-monotonic dependence, with $L_c=4.97$, $6.23$, $6.29$, and $6.02$, respectively. This behaviour reflects the competition between two effects: increasing $E_0$ raises $\lambda_{\rm ph}$ (Table~\ref{tab:onset}), while simultaneously shifting the small-$L$ equilibria towards the horizon, where Eq.~\eqref{eq:nh} ensures that $\lambda$ remains below $\kappa$.

\subsection{The critical distortion}

\begin{figure*}[t]
\includegraphics[width=0.95\textwidth]{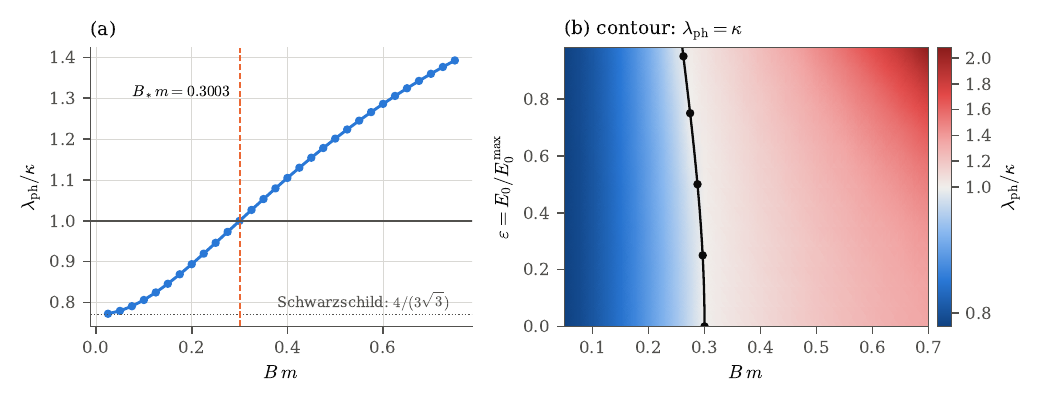}
\caption{(a) Ratio of the Lyapunov exponent of the unstable equatorial photon orbit to the surface gravity for the uncharged seed, as a function of $Bm$. The ratio starts from the Schwarzschild value $4/(3\sqrt3)$ and crosses unity at $B_\ast m=0.3003$. (b) $\lambda_{\rm ph}/\kappa$ in the plane of distortion and charge fraction; the black contour is $\lambda_{\rm ph}=\kappa$ and the dots are the values of Table~\ref{tab:Bstar}. To the right of the contour the chaos bound is violated for all sufficiently large $L$, for any specific charge $q$. Values with $Bm>0.618$ lie outside the range \eqref{eq:Bmax} adopted in this work.}
\label{fig:photon}
\end{figure*}

\begin{table}[t]
\caption{Critical distortion $B_\ast$ at which the photon-orbit exponent equals the surface gravity, $\lambda_{\rm ph}(B_\ast)=\kappa$, for several charge fractions $\varepsilon=E_0/E_0^{\rm max}$ ($m=1$). For $B>B_\ast$ the bound is violated for all sufficiently large $L$, for any $q$.}
\label{tab:Bstar}
\begin{ruledtabular}
\begin{tabular}{cccc}
$\varepsilon$ & $B_\ast$ & $E_0$ & $Q$ \\
\hline
0.00 & 0.30025 & 0.00000 & 0.00000 \\
0.25 & 0.29690 & 0.07773 & 0.14287 \\
0.50 & 0.28768 & 0.15019 & 0.27742 \\
0.75 & 0.27454 & 0.21413 & 0.39825 \\
0.95 & 0.26257 & 0.25851 & 0.48368 \\
\end{tabular}
\end{ruledtabular}
\end{table}

Because the eikonal limit is independent of $q$, the condition $\lambda_{\rm ph}(B,E_0)>\kappa$ is a property of the background alone and determines whether any violation occurs at large $L$. Figure~\ref{fig:photon}(a) shows that, for the seed, $\lambda_{\rm ph}/\kappa$ rises monotonically from the Schwarzschild value $4/(3\sqrt3)\simeq0.770$ and crosses unity at $B_\ast m=0.30025$; at the same time the photon orbit moves outwards, from $r_{\rm ph}=3m$ to $r_{\rm ph}\simeq4.8m$ at $Bm=0.5$, and it reaches $r=\infty$ only at $Bm\simeq0.78$, beyond the range \eqref{eq:Bmax}. Figure~\ref{fig:photon}(b) and Table~\ref{tab:Bstar} show that the charge lowers the critical distortion, to $B_\ast m=0.26257$ at $\varepsilon=0.95$. The scan described in Sec.~\ref{sec:Ldep}, repeated at $0.99B_\ast$ for each nonzero $\varepsilon$ of Table~\ref{tab:Bstar}, finds $\lambda<\kappa$ for all $q>1$ and $L\le3000$, which indicates that $B_\ast$ separates the two regimes and is not only a sufficient condition for violation. In terms of the eikonal quasinormal modes of Sec.~\ref{sec:eikonal}, $B>B_\ast$ is the region in which the damping rate of equatorial high-$\ell$ modes exceeds $\pi T$ in the normalisation of $t$.

\subsection{Dependence on the specific charge}

\begin{table}[t]
\caption{Dependence of the onset $L_c$ on the specific charge $q$ for $\varepsilon=0.5$ ($m=1$). The bracketed number is the static ($L=0$) equilibrium radius $r_0$. For $q\lesssim4 - 6$ (depending on $B$) the Coulomb-supported static branch does not exist, see Eq.~\eqref{eq:qc}.}
\label{tab:qdep}
\begin{ruledtabular}
\begin{tabular}{cccccc}
$B$ & $q=10$ & $q=15$ & $q=30$ & $q=60$ & $q=120$ \\
\hline
0.3 & \begin{tabular}[c]{@{}c@{}}40.51\\ (2.5520)\end{tabular} & \begin{tabular}[c]{@{}c@{}}57.36\\ (2.3377)\end{tabular} & \begin{tabular}[c]{@{}c@{}}110.18\\ (2.2307)\end{tabular} & \begin{tabular}[c]{@{}c@{}}217.95\\ (2.2059)\end{tabular} & \begin{tabular}[c]{@{}c@{}}434.68\\ (2.1998)\end{tabular} \\
0.4 & \begin{tabular}[c]{@{}c@{}}7.52\\ (2.6101)\end{tabular} & \begin{tabular}[c]{@{}c@{}}9.42\\ (2.4751)\end{tabular} & \begin{tabular}[c]{@{}c@{}}14.94\\ (2.4035)\end{tabular} & \begin{tabular}[c]{@{}c@{}}26.18\\ (2.3865)\end{tabular} & \begin{tabular}[c]{@{}c@{}}49.62\\ (2.3823)\end{tabular} \\
0.5 & \begin{tabular}[c]{@{}c@{}}5.07\\ (2.8517)\end{tabular} & \begin{tabular}[c]{@{}c@{}}6.23\\ (2.7441)\end{tabular} & \begin{tabular}[c]{@{}c@{}}9.01\\ (2.6854)\end{tabular} & \begin{tabular}[c]{@{}c@{}}13.26\\ (2.6713)\end{tabular} & \begin{tabular}[c]{@{}c@{}}19.70\\ (2.6678)\end{tabular} \\
\end{tabular}
\end{ruledtabular}
\end{table}

Table~\ref{tab:qdep} shows how the onset depends on $q$. A larger specific charge holds the orbit closer to the horizon at a given $L$, and since $\ro-r_{\rm ph}=O(q/L)$ a larger angular momentum is then needed to approach the photon orbit. Accordingly $L_c$ grows with $q$, from $5.07$ to $19.70$ at $B=0.5$ and from $40.51$ to $434.68$ at $B=0.3$ as $q$ increases from $10$ to $120$. The existence of the violation for $B>B_\ast$ does not depend on $q$, only its onset does. For small $q$ the Coulomb-supported static branch disappears: by Eq.~\eqref{eq:betaq} it requires $\beta_q<E_0A(r_s)$, i.e.\ $q>q_c$ with
\begin{equation}
q_c\equiv\frac{1+E_0^2A_s^2}{2E_0A_s},\qquad A_s\equiv A(r_s),
\label{eq:qc}
\end{equation}
which gives $q_c=5.67$, $4.65$ and $3.96$ for $B=0.3$, $0.4$ and $0.5$ at $\varepsilon=0.5$. Below $q_c$ the only static equilibrium is the field-null point, discussed next.

\section{Beyond the radial phase space}
\label{sec:polar}

The method of Ref.~\cite{Gao:2022ybw} considers the two-dimensional phase space $(r,\pi_r)$. Since the MSS bound concerns the largest Lyapunov exponent, we also linearise the dynamics in the full phase space $(r,\theta,\pi_r,\pi_\theta)$ about the equatorial equilibria. With $E=\sqrt{F(1+N\pi_r^2+\pi_\theta^2/g_{\theta\theta}+L^2/D)}-q\xi_t$, now a function of $(r,\theta)$, reflection symmetry about $\theta=\pi/2$ makes all mixed second derivatives vanish at an equatorial equilibrium. The Jacobian then decouples into the radial block, with eigenvalues $\pm\lambda$ of Eq.~\eqref{eq:lambda}, and a polar block with
\begin{equation}
\lambda_\theta^2=-\frac{F}{g_{\theta\theta}\sqrt X}\,\partial_\theta^2\Big[\sqrt{F(1+L^2/D)}-q\,\xi_t\Big]_{\theta=\pi/2}.
\label{eq:polar}
\end{equation}
with $X$ as in Eq.~\eqref{eq:V}, now evaluated as a function of $(r,\theta)$.

\subsection{Inner branch}

Along the inner branch we find $\lambda_\theta^2\le0$ at every point of every scan of Sec.~\ref{sec:numerics}; the largest value, $6\times10^{-17}\kappa^2$, is zero to round-off and occurs at $L=0$. In fact $\lambda_\theta=0$ exactly for static Coulomb-supported particles, because $V$ depends on $\theta$ only through $A$ and $\mathcal{V}'(A)=0$ at the equilibrium, while $\lambda_\theta^2<0$ for $L>0$. The marginal direction has a simple meaning: every point of the surface $A(r,\theta)=\beta_q/E_0$ is a static equilibrium, so that a particle can be displaced along this surface at no cost in energy. The inner equilibria are therefore stable, or marginal, in the polar direction, the radial exponent is the largest one, and the two-dimensional treatment is complete for this branch.

\subsection{The field-null point}

\begin{figure}[t]
\includegraphics[width=\columnwidth]{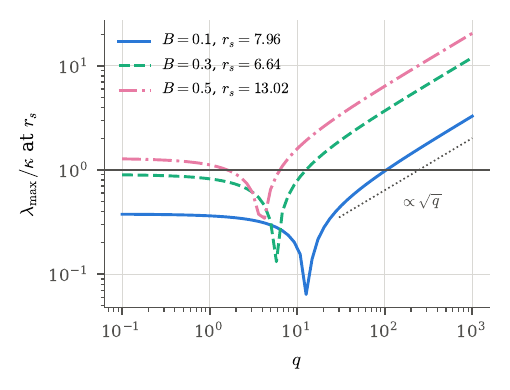}
\caption{Largest Lyapunov exponent of a static particle at the field-null point $r_s$ as a function of its specific charge, for $\varepsilon=0.5$ ($m=1$). For $q<q_c$ the instability is radial and for $q>q_c$ it is polar; both exponents vanish at $q=q_c$, Eq.~\eqref{eq:qc}. The dotted line indicates the $\sqrt q$ growth.}
\label{fig:null}
\end{figure}

\begin{table}[t]
\caption{The field-null point $r_s$ on the equator for $\varepsilon=0.5$ ($m=1$): bifurcation charge $q_c$ of Eq.~\eqref{eq:qc}, exponent of a neutral particle ($q=0$, radially unstable), exponent for $q=15$ (polar instability), and the charge $q_\kappa$ above which the polar exponent exceeds $\kappa$.}
\label{tab:null}
\begin{ruledtabular}
\begin{tabular}{cccccc}
$B$ & $r_s$ & $q_c$ & $\lambda_s/\kappa\,(q=0)$ & $\lambda_s/\kappa\,(q=15)$ & $q_\kappa$ \\
\hline
0.1 & 7.9561 & 13.009 & 0.3774 & 0.1477 & 104.3 \\
0.2 & 6.4684 & 7.569 & 0.6655 & 0.6594 & 24.7 \\
0.3 & 6.6403 & 5.671 & 0.9062 & 1.1623 & 12.6 \\
0.4 & 8.1097 & 4.650 & 1.1131 & 1.6607 & 8.4 \\
0.5 & 13.0213 & 3.959 & 1.2948 & 2.1625 & 6.3 \\
\end{tabular}
\end{ruledtabular}
\end{table}

The second family of static equilibria of Sec.~\ref{sec:static}, at the maximum $r_s$ of the equatorial seed lapse, exists for every $q$ when $Bm<(\sqrt5-1)/2$, and its continuation to $L>0$ appears as the outer equilibria in our scans. At $r_s$ both $\partial_rA$ and $\partial_\theta A$ vanish. The seed field equation $R^{(0)}_{tt}=0$ reads $h^{ij}\nabla_i\nabla_jA=0$ for the seed spatial metric $h_{ij}$, and at a critical point of $A$ it reduces to $h^{rr}\partial_r^2A+h^{\theta\theta}\partial_\theta^2A=0$. Since the Harrison map rescales $g_{rr}$ and $g_{\theta\theta}$ by the same factor $\Hf^2$, Eqs.~\eqref{eq:lambda} and \eqref{eq:polar} give exactly $\lambda_\theta^2=-\lambda^2$, so that $r_s$ is always a saddle, with
\begin{equation}
\lambda_s^2=\frac{A_s^3\,|\partial_r^2A|_s}{\Hf_s^5\,\Sigma_s^2}\,\big|1-2qE_0A_s+E_0^2A_s^2\big| .
\label{eq:lambda_s}
\end{equation}
The instability is radial for $q<q_c$ and polar for $q>q_c$; at $q=q_c$ the Coulomb-supported branch reaches $r_s$ and both exponents vanish (Fig.~\ref{fig:null}). For $q\gg q_c$, $\lambda_s\propto\sqrt q$ without bound, so the bound is violated at $r_s$ for every $B>0$ once $q$ exceeds a value $q_\kappa$, which ranges from $104$ at $B=0.1$ to $6.3$ at $B=0.5$ (Table~\ref{tab:null}). For $Bm\ge0.4$ even a neutral particle at $r_s$ has $\lambda_s>\kappa$. Along the outer equilibria with $L>0$, which occur in our scans only for $q>q_c$, we likewise find radial stability and polar instability, with $\lambda_\theta^2$ up to $12.9\,\kappa^2$ for $B=0.5$, $\varepsilon=0.95$.

These violations have a simple origin. At $r_s$ the gravitational pull and the electric field both vanish, and a charged particle at a null point of a static field is unstable, in the spirit of Earnshaw's theorem, with a growth rate set by $\sqrt{q}$ times the field gradient. The point $r_s$ lies at a distance of order $1/B$, where the geometry is dominated by the external distortion rather than by the horizon (for instance $r_s=6.64m$ for $B=0.3$ and $13.02m$ for $B=0.5$), so these exponents are not controlled by the horizon temperature. They show that a bound of the form $\lambda\le\kappa$ for particle motion cannot be expected to hold away from the near-horizon region, which is where the thermal interpretation underlying Eq.~\eqref{eq:MSS} applies \cite{Hashimoto:2016dfz}.

\section{Discussion and conclusions}
\label{sec:conclusions}

Astrophysical black holes are surrounded by matter and fields, and it is natural to ask whether the bound $\lambda\le\kappa$ on the instability of particle orbits, the classical counterpart of the MSS bound, survives in a distorted environment. We have addressed this question for charged test particles around the Harrison-charged distorted black hole of Ref.~\cite{Nashed:2026ecdbh}. In this geometry the charge leaves the horizon radius and the surface gravity unchanged, so that its effect can be separated from that of the distortion. A controlled analysis first required the physical domain of the solution to be established. We have shown that a regular axis fixes $\Dphi=(1+B^2m^2)^{-1}$, for which the charge identification of Ref.~\cite{Nashed:2026ecdbh} follows from Gauss's law, and that the Harrison factor remains bounded away from zero outside the horizon only for $E_0<Bm/\sqrt{1-B^2m^2}$. The surface $r=\infty$ turns out to be regular and to lie at a finite proper distance, so that the solution must be understood as a local one, and the horizon bounds a trapped region for every admissible charge only if $Bm\le(\sqrt5-1)/2$. Since the spacetime has no asymptotic region, we have formulated the bound through the ratio $\lambda/\kappa$, which is independent of the normalisation of the Killing time. Within this domain we obtained the Lyapunov exponents from the linearised flow in the phase space $(r,\theta,\pi_r,\pi_\theta)$, extending the radial Jacobian approach of Ref.~\cite{Gao:2022ybw} to the polar direction, and supported the numerical results with closed-form expressions for static particles, the near-horizon region and the eikonal limit.

Our analysis leads to a coherent physical picture. For static particles, the Lyapunov exponent admits a closed form and decreases monotonically from $\kappa$ at the horizon, so that static equilibria always respect the bound. For orbiting particles, the leading near-horizon correction lowers the exponent below $\kappa$ for every fixed angular momentum, in agreement with the behaviour found for the Kiselev black hole \cite{Gao:2022ybw}. With increasing angular momentum the equilibria approach the unstable equatorial photon orbit, and their exponent tends to that of the photon orbit, independently of the specific charge of the particle. This limiting exponent exceeds $\kappa$ once the distortion passes a critical value $B_\ast$, which decreases from $B_\ast m=0.300$ for the uncharged seed to $0.263$ near the maximal admissible charge. Beyond $B_\ast$ the bound is violated at a finite distance from the horizon for all angular momenta above an onset $L_c$, which falls with the distortion and grows with the specific charge, whereas just below $B_\ast$ no violation is found in the range scanned. Distortion is therefore the parameter that drives the violation, while the charge facilitates it by lowering $B_\ast$ and, for moderate distortion, $L_c$. Near-horizon equilibria are stable against polar perturbations, or marginally stable in the static case, so that the radial exponent is the largest one there. Further from the horizon, the distortion creates an equatorial point at which both the gravitational and the electric force vanish. Charged particles held there sit at a saddle whose exponent vanishes at a critical specific charge $q_c$, grows as $\sqrt q$ well above it, and eventually exceeds $\kappa$.

These findings place distorted black holes within the general pattern established for charged black holes, in which $\lambda\le\kappa$ holds where the near-horizon (Rindler) approximation underlying the argument of Ref.~\cite{Hashimoto:2016dfz} applies and can fail at a finite distance from the horizon. Distorted black holes differ, however, in the mechanism of the violation. Violation at large angular momentum is controlled by the photon orbit, a structure fixed by the geometry alone, which links the chaos bound to the damping of equatorial eikonal perturbations \cite{Cardoso:2008bp} and to the equatorial shadow studied in Ref.~\cite{Nashed:2026ecdbh}. This mechanism is also distinct from those discussed in Refs.~\cite{Targema:2026mss,Targema:2026geo}. Because the equilibrium conditions are solved anew at every angular momentum, the violations cannot be traced to an inconsistent choice of $L$, and because they persist for the uncharged seed, far from extremality, they cannot be traced to a vanishing surface gravity either. Their origin lies in the environment of the black hole, which reshapes the geometry between the horizon and the external sources, so that the orbital instability is no longer controlled by the horizon temperature.

This work points to several lines of further inquiry. Since the distorted geometry is not separable, generic off-equatorial orbits need not be integrable~\cite{Carter:1968ks,Vasudevan:2005js}, and Lyapunov exponents of bounded chaotic orbits, obtained from the full phase-space flow and from Poincar\'e sections, would provide a more direct test of the bound than the instability of equilibria~\cite{Kala:2026big}. On the field-theoretic side, quasinormal spectra and out-of-time-ordered correlators of probe fields, computed with boundary conditions at the location of the external sources, would establish whether the violation found here for particles has a counterpart in wave dynamics, including Hod's bound on relaxation times. Rotating distorted black holes would expose the interplay between frame dragging, superradiance and the external field, and allow a direct comparison with the Kerr--Newman results of Refs.~\cite{Kan:2021blg,Gwak:2022xje}. Matching the local solution to explicit sources at finite radius \cite{Geroch:1982} would relax the charge constraint of Eq.~\eqref{eq:E0max} and relate $B_\ast$ to the multipole moments of realistic matter distributions, such as accretion discs or surrounding haloes, thereby clarifying whether the regime of violation is astrophysically accessible. Finally, distorted black holes in modified theories of gravity, where such solutions are available, would reveal whether the critical distortion is a universal feature of the photon-orbit mechanism or depends on the underlying gravitational dynamics.

\begin{acknowledgments}
The author RP acknowledges the research facilities at the IUCAA Centre for Astronomy Research and Development (ICARD), HNB Garhwal University. The author HN acknowledges financial support from the Anusandhan National Research Foundation (ANRF), through the Science and Engineering Research Board (SERB) Core Research Grant (Grant No.\ CRG/2023/008980).
\end{acknowledgments}

\section*{Data availability}
This manuscript has no associated data. All results presented in this work are based on analytical calculations and numerical computations described in the manuscript.

\appendix

\section{Near-horizon expansion}
\label{app:nh}

\begin{table}[t]
\caption{Numerical check of the near-horizon expansion \eqref{eq:nh}: slope $(\lambda^2/\kappa^2-1)/(r_0-r_h)$ obtained from the exact Jacobian exponent at large $q$, compared with the prediction $-2D^{\prime}(r_h)/(D(r_h)+L^2)$ (40-digit arithmetic, $m=1$).}
\label{tab:nhcheck}
\begin{ruledtabular}
\begin{tabular}{cccccc}
$(B,\varepsilon)$ & $L$ & $q$ & $r_0-r_h$ & slope & prediction \\
\hline
(0.3, 0.50) & 0 & $10^{3}$ & 2.901e-05 & -1.484942 & -1.484983 \\
(0.3, 0.50) & 0 & $10^{5}$ & 2.901e-09 & -1.484983 & -1.484983 \\
(0.3, 0.50) & 2 & $10^{3}$ & 6.348e-05 & -0.678666 & -0.678663 \\
(0.3, 0.50) & 2 & $10^{5}$ & 6.348e-09 & -0.678663 & -0.678663 \\
(0.3, 0.50) & 5 & $10^{3}$ & 2.444e-04 & -0.176356 & -0.176246 \\
(0.3, 0.50) & 5 & $10^{5}$ & 2.445e-08 & -0.176246 & -0.176246 \\
(0.3, 0.50) & 10 & $10^{3}$ & 8.896e-04 & -0.048805 & -0.048367 \\
(0.3, 0.50) & 10 & $10^{5}$ & 8.908e-08 & -0.048367 & -0.048367 \\
(0.5, 0.95) & 0 & $10^{3}$ & 4.617e-06 & -0.683399 & -0.683400 \\
(0.5, 0.95) & 0 & $10^{5}$ & 4.617e-10 & -0.683400 & -0.683400 \\
(0.5, 0.95) & 2 & $10^{3}$ & 1.183e-05 & -0.266691 & -0.266693 \\
(0.5, 0.95) & 2 & $10^{5}$ & 1.183e-09 & -0.266693 & -0.266693 \\
(0.5, 0.95) & 5 & $10^{3}$ & 4.970e-05 & -0.063472 & -0.063480 \\
(0.5, 0.95) & 5 & $10^{5}$ & 4.970e-09 & -0.063480 & -0.063480 \\
(0.5, 0.95) & 10 & $10^{3}$ & 1.849e-04 & -0.017026 & -0.017058 \\
(0.5, 0.95) & 10 & $10^{5}$ & 1.850e-08 & -0.017058 & -0.017058 \\
\end{tabular}
\end{ruledtabular}
\end{table}

Consider the reduced metric
\begin{equation}
\dd s^2=-F\,\dd t^2+N^{-1}\dd r^2+D\,\dd\phi^2 ,
\label{eq:app_metric}
\end{equation}
and expand near the horizon in $\delta\equiv r-\rh$,
\begin{align}
F&=F_1\delta+F_2\delta^2+O(\delta^3),\nonumber\\
N&=N_1\delta+N_2\delta^2+O(\delta^3),\nonumber\\
G&\equiv1+\frac{L^2}{D}=G_0+G_1\delta+O(\delta^2),\nonumber\\
\xi_t&=\xi_0+\xi_1\delta+\xi_2\delta^2+O(\delta^3),
\label{eq:app_expansions}
\end{align}
so that the surface gravity is
\begin{equation}
\kappa^2=\frac{F_1N_1}{4}.
\label{eq:app_kappa}
\end{equation}
With $W\equiv\sqrt{FG}=\sqrt X$, the force balance and Eq.~\eqref{eq:lambda} give
\begin{equation}
q=\frac{W'}{\xi_t'},\qquad
\lambda^2=-\frac{FN}{W}\Big(W''-W'\frac{\xi_t''}{\xi_t'}\Big).
\label{eq:app_lambda}
\end{equation}
We now set
\begin{equation}
F=\delta\varphi,\qquad N=\delta\nu,\qquad W=\sqrt\delta\,\psi,\qquad \psi=\sqrt{\varphi G},
\label{eq:app_rescale}
\end{equation}
so that
\begin{equation}
\frac{FN}{W}=\delta^{3/2}\,\frac{\nu\psi}{G},
\label{eq:app_prefactor}
\end{equation}
and Eq.~\eqref{eq:app_lambda} becomes
\begin{equation}
\lambda^2=\frac{\nu\psi}{G}\Big[\frac{\psi}{4}-\delta\psi'+\frac{\delta\psi}{2}\frac{\xi_t''}{\xi_t'}\Big]+O(\delta^2).
\label{eq:app_lambda_delta}
\end{equation}
To first order in $\delta$ we need
\begin{align}
\frac{\nu\psi^2}{4G}&=\frac{\nu\varphi}{4}=\kappa^2+\frac{\delta}{4}\left(N_1F_2+N_2F_1\right),\nonumber\\
\psi'&=\frac{F_2G_0+F_1G_1}{2\sqrt{F_1G_0}},\nonumber\\
\frac{\xi_t''}{\xi_t'}&=\frac{2\xi_2}{\xi_1},
\label{eq:app_coefficients}
\end{align}
which yield Eq.~\eqref{eq:nh_general}. The leading term reproduces $\lambda\to\kappa$ \cite{Hashimoto:2016dfz} for any $L$, and the force balance fixes the distance of the equilibrium from the horizon,
\begin{equation}
\delta\simeq\frac{F_1G_0}{4q^2\xi_1^2}.
\label{eq:app_delta}
\end{equation}

For the charged distorted black hole all quantities are evaluated at $\rh$, where $\Hf=1$. The ratio $N/F$ gives
\begin{equation}
\frac{N}{F}=\Sigma^{-2}
\quad\Longrightarrow\quad
\frac{N_2}{N_1}-\frac{F_2}{F_1}=-\frac{2\Sigma'}{\Sigma}.
\label{eq:app_NF}
\end{equation}
Writing
\begin{equation}
A^2=a_1\delta+a_2\delta^2+\dots,\qquad
a_1=\Sigma f',\qquad
\frac{a_2}{a_1}=\frac{f''}{2f'}+\frac{\Sigma'}{\Sigma},
\label{eq:app_A2}
\end{equation}
and using
\begin{equation}
\xi_t=E_0A^2+E_0^3A^4+O(A^6),
\label{eq:app_xi}
\end{equation}
one finds
\begin{align}
\frac{4\xi_2}{\xi_1}&=\frac{2f''}{f'}+\frac{4\Sigma'}{\Sigma}+4E_0^2\Sigma f',\nonumber\\
-\frac{2G_1}{G_0}&=\frac{2L^2D'}{D(D+L^2)}.
\label{eq:app_xiG}
\end{align}
Hence
\begin{align}
\frac{\lambda^2}{\kappa^2}-1={}&\Big\{2\Big[\frac{f''}{f'}+\frac{\Sigma'}{\Sigma}+2E_0^2\Sigma f'\Big]\nonumber\\
&+\frac{2L^2D'}{D(D+L^2)}\Big\}\delta+O(\delta^2).
\label{eq:app_bracket}
\end{align}
On the equator,
\begin{align}
\frac{f''}{f'}&=-\frac{2}{r}+\frac{4B^2r}{\Omega^2},\nonumber\\
\frac{\Sigma'}{\Sigma}&=\frac{2B^2r}{\Omega(1+\Omega)}-\frac{4B^2r}{\Omega^2},\nonumber\\
\frac{D'}{D}&=\frac{2}{r}-\frac{2B^2r}{\Omega(1+\Omega)}-2E_0^2\Sigma f',
\label{eq:app_equator}
\end{align}
where the last relation follows from Eq.~\eqref{eq:FND} with
\begin{equation}
\Hf'(\rh)=-E_0^2\Sigma f'.
\label{eq:app_Lambdaprime}
\end{equation}
Therefore
\begin{equation}
\frac{f''}{f'}+\frac{\Sigma'}{\Sigma}+2E_0^2\Sigma f'=-\frac{D'}{D},
\label{eq:app_identity}
\end{equation}
and the coefficient in Eq.~\eqref{eq:app_bracket} collapses to
\begin{equation}
-\frac{2D'}{D}+\frac{2L^2D'}{D(D+L^2)}=-\frac{2D'}{D+L^2},
\label{eq:app_final}
\end{equation}
which is Eq.~\eqref{eq:nh}.


\bibliography{manuscript/maindistorted}

\end{document}